\documentclass[aps,pra,superscriptaddress,twocolumn,amsmath,amsfonts,amssymb,floatfix]{revtex4-1}
\usepackage{enumerate}
\usepackage{mathtools}
\usepackage{amsmath}
\usepackage{graphicx}
\usepackage{epsfig}
\usepackage{sidecap}
\usepackage{hyperref}
\usepackage{color}
\usepackage{subfigure,array}
\usepackage{verbatim}
\usepackage{multirow}

\usepackage{enumerate}
\usepackage{bm}

\begin{document}

\title{Investigation of Quantum Fluid Transition and its potential in Quantum Sensing}

\author{Shivam Singh}
\affiliation{Department of Physics, School of Engineering and Applied Sciences, Bennett University, Greater Noida, UP-201310, India}
\author{Poulomi Sadhukhan}
\affiliation{Department of Physics, School of Engineering and Applied Sciences, Bennett University, Greater Noida, UP-201310, India}
\author{Ayan Khan} \thanks{ayan.khan@bennett.edu.in}
\affiliation{Department of Physics, School of Engineering and Applied Sciences, Bennett University, Greater Noida, UP-201310, India}
\affiliation{Photonics Research Center, School of Engineering and Applied Sciences, Bennett University, Greater Noida, UP-201310, India}
\begin{abstract}
In this article, we study the droplet solution in Q1D and analyze its transition to the localized state. The fundamental motivation is to comment on the nature of transitions and evaluate their potential role in quantum sensing. In this context, we calculate physically relevant quantities and observe their variation against a fixed Hamiltonian parameter (scaled chemical potential jn this case). Further we calculate the quantities which are relevant from the quantum information perspective, such as Shannon entropy, Fisher information, Fidelity susceptibility, and Wigner function. We observe  distinct minima in fidelity susceptibility in the vicinity of the critical chemical potential as the boundary between the droplet and the soliton state. Later, we calculate the Wigner function to extract information about the non classicality of these quantum states.
\end{abstract}

\date{\today}

\maketitle
\section{Introduction}	
In recent years, the research on quantum liquids has been the subject of deep interest among the ultra-cold atomic gasses community. Further, from the perspective of application, they pose significant potential in quantum sensing.

Quantum sensors rely on quantum properties-such as superposition and entanglement-to detect tiny changes in gravity, magnetic fields, time, and temperature. Because quantum particles react strongly to their surroundings, they outperform traditional classical sensors.

Using the unique physics of quantum droplets—self-bound macromolecular structures stabilized by a delicate balance between attractive forces and quantum fluctuations-scientists are solving two of the biggest roadblocks in quantum sensing: environmental noise and measurement decoherence \cite{foster2026quantum}.

The theoretical prediction of the creation of quantum droplets in binary BEC came in 2015 \cite{Petrov_2015}. Soon, it was experimentally verified \cite{cabrera_2018}. These unique liquid like states are the small clusters of atoms formed trough the competition between attractive mean field (MF) and repulsive beyond mean field forces \cite{Cappellaro_2018}. The idea is based on the Lee-Huang-Yang’s (LHY) correction \cite{Lee_1957} to the MF Gross-Pitaevskii equation (GPE) \cite{Gross_1961, Pitaevskii_1961} predicted over seven decades ago. 

It is also important to mention that the liquid like state and super-solid states(where the system provides unique property of superfluid along with lattice ordering) are also experimentally observed in the mean time \cite{Ferrier_2016, Kadau_2016,bottcher2019transient,tanzi,chomaz,donner,sohmen2}. In all these cases the stabilization mechanism is governed by the BMF interaction. 

In binary Bose-Einstein condensates (BECs), the interplay between the mean-field and LHY terms hinges intricately on the balance between inter-species and intra-species coupling constants. Theoretical insights, established prior to experimental verification, propose a fascinating scenario: if the square of the inter-species coupling constant surpasses the product of the intra-species coupling constants, the collapse of the binary mixture is effectively mitigated (see Fig.~\ref{cartoon}). This delicate balance paves the way for the emergence of a dilute, liquid-like droplet state \cite{Petrov_2015}, demonstrating a notable deviation from collapse and showcasing a unique phase behavior in such quantum systems. %In this elegant sphere, first experimental observation was on dipolar condensate of $^{167}{Dy}$ \cite{Ferrier_2016, Kadau_2016} and droplet formation has been observed for a mixture of two hyper fine state in $^{39}K$ \cite{cabrera_2018}. Afterwards, theoretical explanation had came in to this picture \cite{Wachtler_2016}. 

Later, the role of BMF interaction was also incorporated for quantum gasses at lower dimensions \cite{petrov_1d} leading to the investigation of the soliton droplet transition \cite{astrakharchik2018dynamics,tylutki2020collective}. Very recently, interest has moved towards studying these one-dimensional droplets from the perspective of quantum information theory and decoherence, an important aspect from the perspective of quantum sensing \cite{siddik2024information,barshilia2025quantum,das2025one,jogania2026interaction}.

It must be noted here that a quantum liquid in one-dimension (1D) can never form a condensate, while through a suitable trap management one can reduce a 3+1 dimensional BEC to a 1+1 dimension condensate. This is commonly known as cigar-shaped BEC and is considered a quasi one-dimensional (Q1D) system. Interestingly in Q1D the BMF interaction appears as quartic nonlinearity as compared to the quadratic case in 1D. Also in Q1D the MF interaction is attractive, while BMF interaction is repulsive, which is just reversed in 1D system \cite{Debnath_2021}.

Previously, we have analyzed the dropleton-soliton transition in Q1D while we modulated the trap \cite{debnath2022dropleton}. The result revealed that the transition is smooth.
However, the transition of quantum fluid from a localized soliton like state to droplets in homogeneous systems is not yet appropriately addressed. We do note a discussion of this intriguing transition for the 1D system through the calculation of Shannon entropy and Fisher information \cite{siddik2024information} where a broader region of extrema is noted as the transition window.
In our previous investigation in Q1D system we have argued that the critical chemical potential (scaled) at the point where the quantum pressure is zero, might be the starting point leading to a soliton-droplet transition. However, a detailed analysis of this comment requires validation.

Hence, in this article, we plan to address the following aspects in a Q1D quantum fluid: (i) A deeper investigation of the transition boundary by calculating the physical observables like condensate fraction, superfluid fraction, compressibility, and sound velocity; and (ii) study the implications of these exotic quantum states in quantum sensing. For this purpose, we specifically calculate the Shannon entropy (SE), Fisher information (FI), fidelity susceptibility (FS) and Wigner function (WF).

%Motivated by the recent application of quantum informatic tools in understanding the droplets, here we plan to extend our investigation dropleton-soliton transition in Q1D by using the quantum informatic tools like Shanon entropy (SE) and Fisher information (FI). 

To be more precise, our intention is to see the nature of the change of entropy on the onset of quantum droplets. Shannon entropy is susceptible to a global change in the probability density distribution while Fisher information is susceptible to local changes of the distributions in
a small region. From a statistical perspective, Fisher information serves as a refined metric to quantify the inherent disorder or smoothness within a probability density function. This elegant measure captures the essence of uncertainty in a system, offering a complementary yet profound view alongside other information metrics. In essence, FI provides subtle information through which we can extract and interpret information from complex systems, harmonizing the interplay between disorder and order with remarkable efficiency. So, these two information measures are contrary to each other and give us efficient information from many complex systems.

We have also noted earlier that Fidelity Susceptibility (FS) can also be used as a good marker to study the transition from one quantum state to another \cite{khan2009ground} since it measures the proximity of two quantum states. Hence, we plan to employ the same as well. Since our final objective is to comment on suitability of quantum states in sensing purposes, we then have a plan to extend our investigation to capture the phase-space behavior through the Wigner function calculation  \cite{barshilia2025quantum}. The Wigner function allows us to capture phase coherence and helps to identify non classical excitation modes within the
droplet. This quasi probability distribution might show an interference pattern and negative values in the distribution which is a hall mark of quantum-ness of the system and in the hind sight it allows quantum sensors to surpass classical precision limits.

In this article, we first briefly review the Q1D model in Sec.~\ref{theory} and then calculate the physical observable using the scaled chemical potential as the variable Hamiltonian parameter in Sec.~\ref{observable}. We study quantum informatics tools like SE, FI and FS along with WF in Sec.~\ref{FS}. The conclusion is drawn in Sec.~\ref {conclusion}.

%have planned to analyze the properties of BECs during the formation of quantum droplet with in the structure of information theoretic approach. To be more precise, our intention was to see the nature of change of entropies during the onset of quantum droplets. For this purpose, we have consider the four information measures named as: Shannon entropy, Fisher information, Rényi entropy, and Tsallis entropy. Each type of entropy provides a different perspective on information and uncertainty, with specific applications depending on the context and requirements of the analysis.

 %Whereas, Rényi entropy deal with the quantum entanglement \cite{Bovino_2005} and thermodynamic stability of black hole \cite{Czinner_2016}. And, Tsallis entropy proves exceptionally adept at probing non-extensive phenomena within self-gravitating systems and heterogeneous plasmas. Its formulation elegantly extends beyond traditional entropy measures, offering profound insights into the complex, non-uniform behavior of these intricate systems \cite{Tsallis_2009}.   

%\newpage
\section{Theoretical Formulation}\label{theory}
The atom-atom collision leading to Bose-Einstein condensate in ultra-dilute and ultra-cold atoms turns out as a nonlinear phenomenon. This nonlinear nature is well captured in the Gross-Pitaevskii equation \cite{Gross_1961, Pitaevskii_1961, Dalfovo_1999}. %There are many interesting nonlinear media in ultracold quantum gasses which were theoretically predicted by the Gross-Pitaevskii equation\cite{Gross_1961, Pitaevskii_1961}. 
%Consequently, it was also observed experimentally \cite{Dalfovo_1999}. 
In these systems, the delectate balance between diffraction/dispersion and nonlinearity can produce numerous localized modes like dark and bright solitons as a result of nonlinear defocusing and self-focusing respectively \cite{Pethick_2008}. In BEC, by tuning the atom-atom interaction, we can easily set the nonlinearity to self-focusing or defocusing mode \cite{Pethick_2008}.
\begin{comment}
Therefore, Gross-Pitaevskii equation is :\\
\begin{equation}\label{Eq. GP eqn}
	i \hbar \frac{\partial \psi(r,t)}{\partial t} = \Big[ -\frac{\hbar^{2}}{2m} \nabla^{2} + g | \psi(r,t)|^{2} + V_{ex}(r)   \Big]\psi(r,t)
\end{equation}
\\
where, $g$ is the interaction strength between the particle and $V_{ex}$ is external potential.\\    
\end{comment}

In the last decade, we have encountered a quantum jump in BEC research when Petrov proposed the idea of clustering of atoms and the formation of a liquid like state in binary BEC \cite{Petrov_2015} in a situation where the effective mean-field interaction is nearly zero, leading the beyond mean-field interaction to play a pivotal role. Soon it was experimentally demonstrated in a homoneuclear setup using two hyperfine states of $^{39}K$ ($|F=1,\,m_F=-1\rangle$ and $|F=1,\,m_F=0\rangle$) \cite{Cappellaro_2018}. Later, a similar observation was made in the heteronuclear mixture of $^{23}Na$ and $^{87}Rb$ \cite{guo2021lee}.
\begin{figure}
    \centering
    \includegraphics[width=1\linewidth]{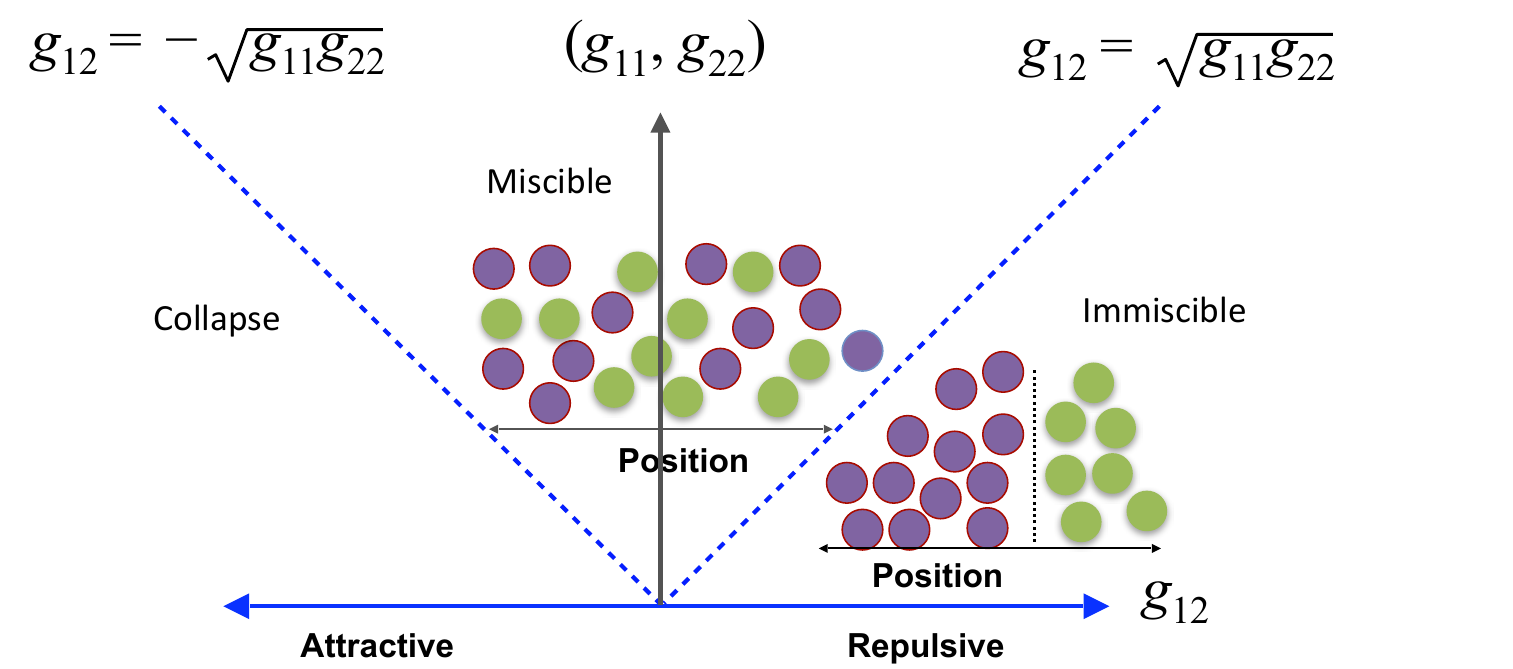}
    \caption{(Color Online) Schematic description of different mixing mechanism of Binary BEC. When two components are well separated we call them as immiscible mixture while when they are well mixed we call it as miscible state. Here, $g_{11}$ and $g_{22}$ denotes intra-species interaction strength while $g_{12}$ describes the inter-species interaction. For $g_{12}=-\sqrt{g_{11}g_{22}}$ the system collapses however the droplet formation can be seen when $g_{12}\rightarrow-\sqrt{g_{11}g_{22}}$.}
    \label{cartoon}
\end{figure}

As Fig.~\ref{cartoon} describes, in the realm of MF theory, when inter-species ($g_{12} $) attraction is lager than the average the intra-specie repulsion ( $g_{11}, g_{22}$) then the mixture will collapse. This implies that when the effective MF interaction $\delta g=-g_{12}+\sqrt{g_{11}g_{22}}\rightarrow0_{-}$, at the brink of condensate collapse, the small contribution of the BMF interaction turns out to be important and supports the stabilization and clustering of the condensate. 

A systematic calculation of binary-BEC with LHY contribution modifies the well known GP equation where we find the addition of a quartic nonlinearity. Thus in three dimensions the extended GP equation reads, 
\begin{equation}\label{eq:CQNLSE}
	i \hbar \frac{\partial \psi }{\partial t } = \Big[ - \frac{\hbar^{2}}{2m} \nabla^{2} + V_{trap} + U |\psi|^{2} + U^{'} |\psi|^{3} \Big] \psi.
\end{equation}
The two-component equation has been reduced to an effective one component equation by considering that spatial modes are indistinguishable such that $n_{i=1,2} = |\psi|^{2} $. Here, $V_{trap}$ denotes the external potential $U$ denotes the effective interaction strength of the MF and $U'$ describes the interaction strength of the BMF. It must be noted here that $U$ is attractive in nature and $U'$ is repulsive \cite{Debnath_2021}. More precisely, $U$ = $  \frac{\delta g}{2}n$ and $U^{'} $ = $\frac{4 m^{3/2}}{3 \pi^{2} \hbar^{3}} (n g_{11})^{5/2} n^{3/2} $.

It is now possible to reduce the $3+1$ dimension equation to $1+1$ dimension via well known dimension reduction scheme \cite{atre2006class}. 
For Eq.\ref{eq:CQNLSE}, external potential ($V_{trap}$), can be decomposed into two components; the transverse component, $V_{T}(y,z) = \frac{1}{2} m \omega^{2}_{\perp} (y^{2} + z^{2})$ and longitudinal component, $V_{L}(x) = \frac{1}{2} m \omega_{o}^{2} x^{2}$ where $\omega_{\perp}$ and $\omega_{o}$ is the transverse and longitudinal trap frequencies respectively. Applying a stronger confinement in the transverse direction such that $\omega_{\perp}>>\omega_0$, the physical system can be reduced to a cigar-shaped geometry which is also considered quasi one-dimensional (Q1D).

After implementing the dimensional reduction scheme, our Q1D equation of motion can be written as,
%However, the characteristic length scale is $a_{\perp} = \sqrt{\frac{\hbar}{m w_{\perp}}}$ but for the quasi one dimension it would be, $a_{x}/a_{\perp} \approx \sqrt{10}$. Here, $a_{x} $ will be $ a_{x} = \sqrt{\frac{\hbar}{m \omega_{o}}}$ \cite{Salasnich_2002, Das_2020}. 
%In order to reduce the dimension of Eq.(\ref{eq:CQNLSE}) in an effective one dimension equation we apply the following ansatz, \cite{Debnath_2021};
%\begin{equation}
%	\psi(r,t) = \frac{1}{\sqrt{2 \pi a_{B} a_{\perp}}} \psi \Big( \frac{x}{a_{\perp}}, \omega_{\perp} t\Big) e^{\Big(-i \omega_{\perp} t - \frac{y^{2} + z^{2}}{a_{\perp}^{2}}\Big)}
%\end{equation}
%The resulting NLSE in Q1D can be noted as;
\begin{eqnarray}\label{eq: Q1D CQNLSE}
    i \frac{\partial \psi(r,t)}{\partial t } &=& \left[- \frac{1}{2} \frac{\partial^{2}\psi(x,t)}{\partial x^{2}} + \frac{1}{2} K x^{2} 
	+ G_{1} |\psi(x,t)|^{2} \right.\nonumber\\&& \left.+ G_{2}|\psi(x,t)|^{3}	\right] \psi(x,t)
\end{eqnarray}
where $G_{1} = \frac{\delta g nm }{4 \pi a_{B} \hbar^{2}}$, $G_{2} = \frac{\sqrt{2}}{3} \frac{m^{3/2} n^{3/2} g_{sym}^{5/2}}{\pi^{2} a_{B}^{3/2} a_{\perp} \hbar^{5}}$ and $K = {\omega_{o}^{2}}/{\omega_{\perp}^{2}}$.

The stationary solution $\psi(x)$ is noted as \cite{Debnath_2021}, 
%considered an ansatz of the form of, $\psi(x,t) = \phi(x,t) \text{ } exp[i(\chi(x, t)) + \mu t]$ and put in the Eq.(\ref{eq: Q1D CQNLSE}). where, $\phi(x, t)$ says about amplitude contribution and $\chi(x, t)$ represent the non-trivial phase and $\mu $ being the chemical potential. In Q1D geometry we can neglect effect of trapping potential on the B
%ECs near the center of the trap. By taking into this account stable solution can be written as \cite{Debnath_2021}.
\begin{equation}
	\psi(x) = \frac{1 + 12 \mu_g}{1 + \sqrt{12 \mu_g } \text{ } \cosh(\sqrt{|g|} \text{ } x)},
    \label{eq:inital_ansatz}
\end{equation}
where $g=G_1/2$ and $\mu_g$ is a scaled chemical potential considered as $\mu_0/g$. $\mu_0$ is the chemical potential of the system that remains negative and in Q1D system $g$ is also attractive. Hence, $\mu_g$ is effectively positive.
\begin{figure}
	\centering
	\includegraphics[width = 0.90\linewidth]{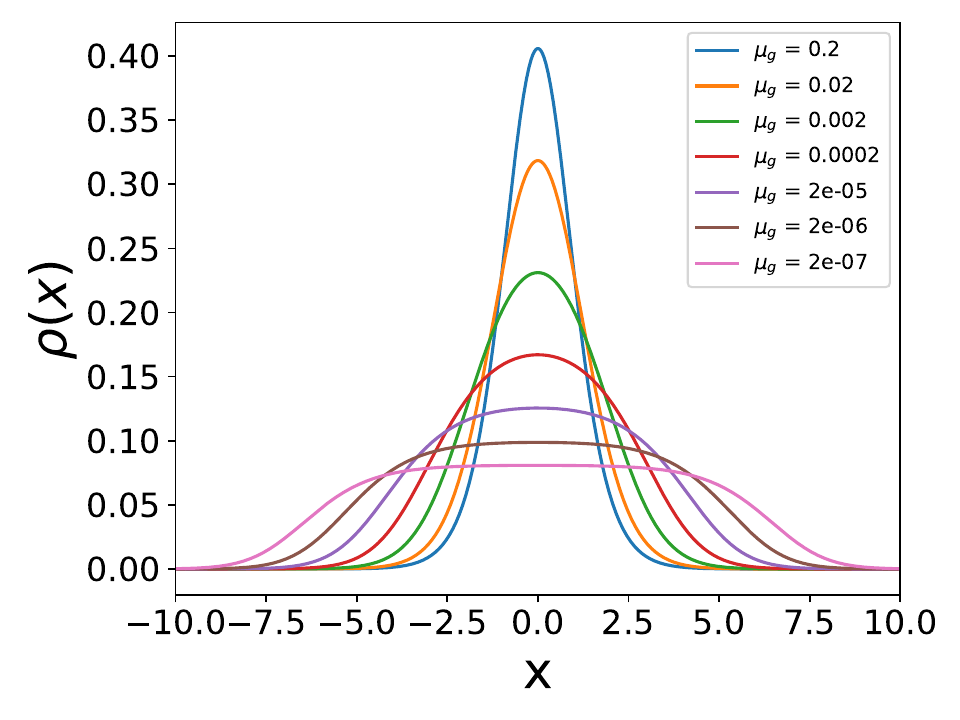}
	\caption{(Color Online) The figure illustrates the evolution of the density profile, ($\rho(x)$=$|\psi(x)|^{2}$), for different values of the chemical potential ($\mu_g$). As ($\mu_g$) is varied from (0.2) to (2 $\times$ $10^{-7}$), the density profile undergoes a transition from a localized (soliton-like) configuration to a flat-top structure. This evolution demonstrates the gradual broadening and flattening of the density distribution with decreasing ($\mu_g$). Throughout the calculation, the interaction parameter is fixed at ($|g|=1$).}\label{density_plot}
\end{figure}

In Fig~\ref{density_plot} we have plotted the density ($\rho(x)=|\psi(x)|^2$) calculated from Eq.(\ref{eq:inital_ansatz}) for different values of $\mu_g$ ($|g|$ is fixed at $1$ throughout the calculation). We can clearly see that with decreasing $\mu_g$ the localized density gradually flattens, suggesting the formation of the droplets.
\begin{figure}
    \centering
    \includegraphics[width=1.\linewidth]{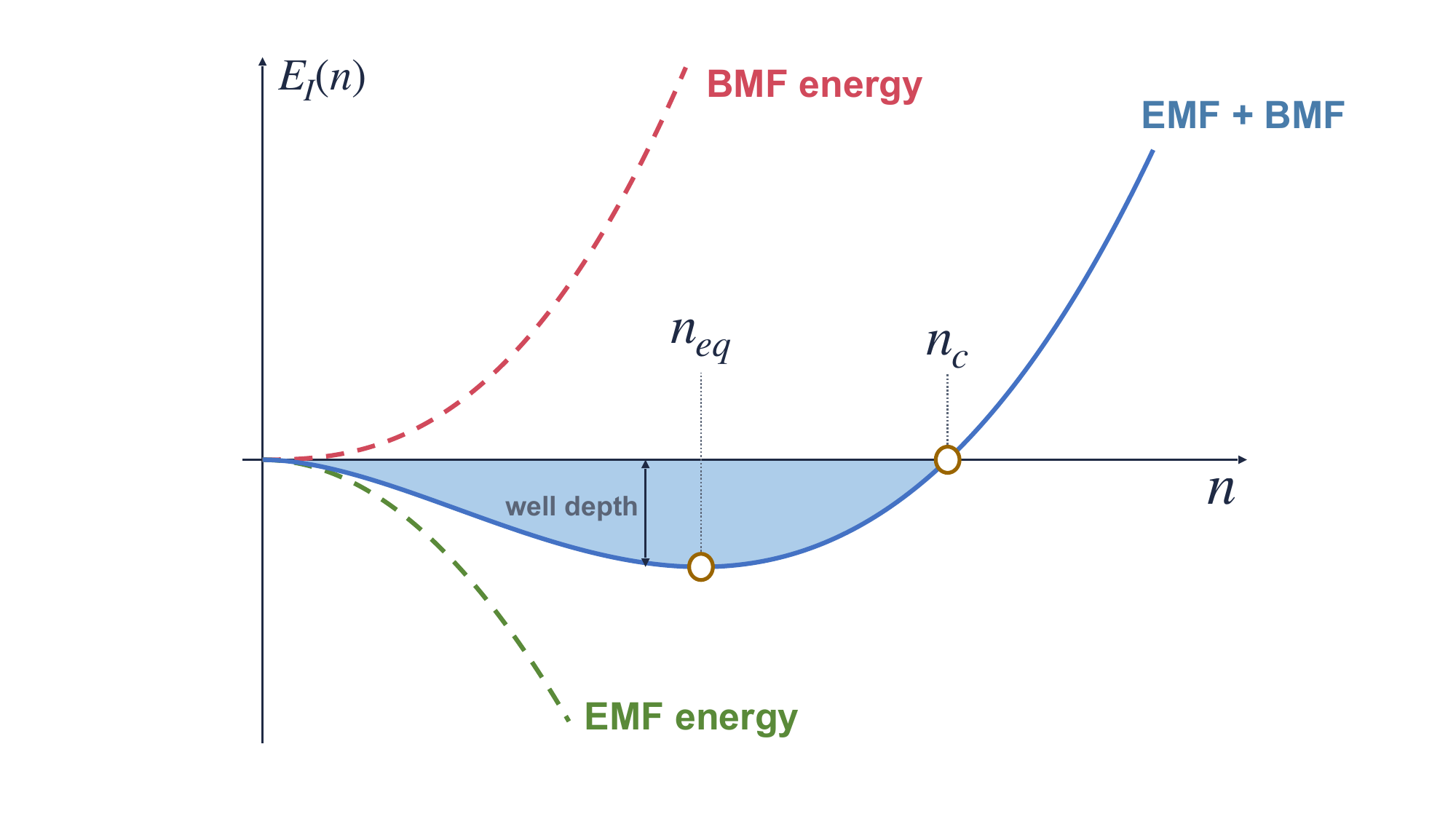}
    \caption{(Color Online) Schematic representation of the competition between effective MF or EMF (green dashed line) and BMF interaction (red dashed line) and resulting effective interaction (blue solid line). The minima of the effective interaction denotes the equilibrium position where the quantum pressure ceases to exists. At this point the density is denoted as critical density ($n_{eq}$) and the point where effective interaction intersects the density axis, we call the density at that point as critical density ($n_c$). At equilibrium density we expect the transition from droplet to soliton or vise-versa to get instigated.}
    \label{equi}
\end{figure}

In the schematic diagram of Fig.~\ref{equi} we have tried to illustrate the physical picture. At this stage, our main focus is in the region where the effective interaction is minimum. In this region, the quantum pressure is zero, which implies that $\mathcal{P}=\mathcal{E}_I-n\frac{d\mathcal{E}_I}{dn}=0$, where $\mathcal{E}_I$ is the effective interaction energy and $n$ stands for density. From our observed critical density, we have commented that the critical chemical potential is about $\sim -0.02$. At this point, the atoms start clustering and droplet formation begins \cite{Debnath_2021}. We expect this signature in our physical observables, which we plan to study in the next section.

\section{Physical Observables}\label{observable}
The interpretation of BEC requires observables that describe both their macroscopic occupation and their response to external perturbations. Therefore, the condensate fraction, the superfluid fraction, and the compressibility provide complementary information about the quantum and thermodynamic properties of the system. Collective sound propagation gives an additional way to examine the equation of state. It is important to distinguish BEC from superfluidity. The condensate fraction measures the occupation of the macroscopically populated natural orbital, whereas the superfluid fraction characterizes the response of the system to the superfluid flow. These quantities are related, but are not generally identical.

In the following, the observables are introduced in a form relevant to a
one-dimensional density profile $\rho(x, \mu_g) = |\psi(x, \mu_g)|^2$. The precise interpretation of each expression depends on the normalization of the wavefunction (which happened to be unity here), length of the system, and whether the calculation describes a zero- or finite-temperature system.

\subsection*{Condensate Fraction and Superfluid Fraction}
The superfluid fraction is an important quantity for characterizing the superfluid response of a quantum fluid. It describes the fraction of the system that contributes to superfluid transport. Unlike the condensate fraction, which is determined from the occupation of a natural orbital, the superfluid fraction is associated with the response of the system to an
imposed flow or phase twist. 
\begin{figure}[htbp]
    \centering
    \includegraphics[width=0.9\linewidth]{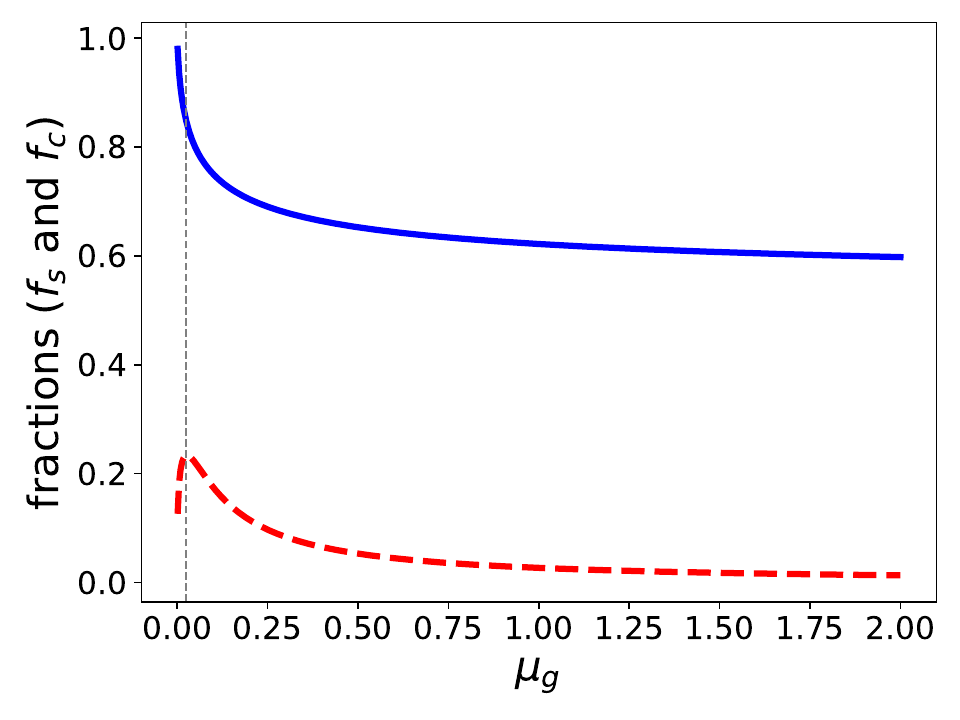}
    \caption{(Color Online) Figure describes the variation of fractions (superfluid ($f_s$) and condensate($f_c$)) with the chemical potential ($\mu_g$). Superfluid fraction plotted with blue solid line whereas condensate fraction appears with red dashed line. }
    \label{fig:mu_vs_fraction}
\end{figure}
To determine the superfluid and condensate fractions, we adopt the theoretical framework laid down earlier \cite{penrose1956bose, pitaevskii2016bose}.%and computational methodology developed in our earlier submitted work \cite{singh2026fragmentation}. 
We now evaluate these quantities from the corresponding density profile and condensate wavefunction, which allows us to investigate the behavior of superfluidity and condensation as the system parameter is varied. The variation is captured in Fig.~\ref{fig:mu_vs_fraction}, with the solid blue curve representing the superfluid fraction, while the dashed red curve depicts the condensate fraction. 

The figure can be understood considering that the flat-top droplets turn sharper and localized solitonic peaks as $\mu_g$ changes. As a result, the minimum density \(n_{\min }\) in the troughs between the peaks drops exponentially. Because \(f_{s}\) is dominated by \(\int n(x)^{-1} dx\), the shrinking overlap between adjacent peaks throttles the phase stiffness throughout the system. However, in the case of the condensate fraction as we move into the soliton regime, the peak density increases, or the effective attraction strengthens relative to the stabilizing LHY pressure. Stronger effective interactions and higher local densities enhance quantum fluctuations, pushing more atoms out of the zero-momentum condensate mode and lowering \(f_{c}\). Nevertheless, we observe a 'kink' at the equilibrium density corresponding to $\mu_g\sim 0.02$. The progressive depletion of the flat plateau vanishes as the system enters a compressible, kinetic-energy-dominated soliton regime, where the density profile is dictated by the balance between kinetic dispersion and MF attraction. Hence, this transition leaves a signature at the equilibrium density, where the effective pressure is zero. Hence, it is important to understand the nature of the compressibility of the fluid to get enlightened about the transition more closely, which we carry out in the next subsection.

\subsection*{Compressibility and Sound Velocity}
\begin{figure}[htbp]
    \centering
    \includegraphics[width=0.9\linewidth]{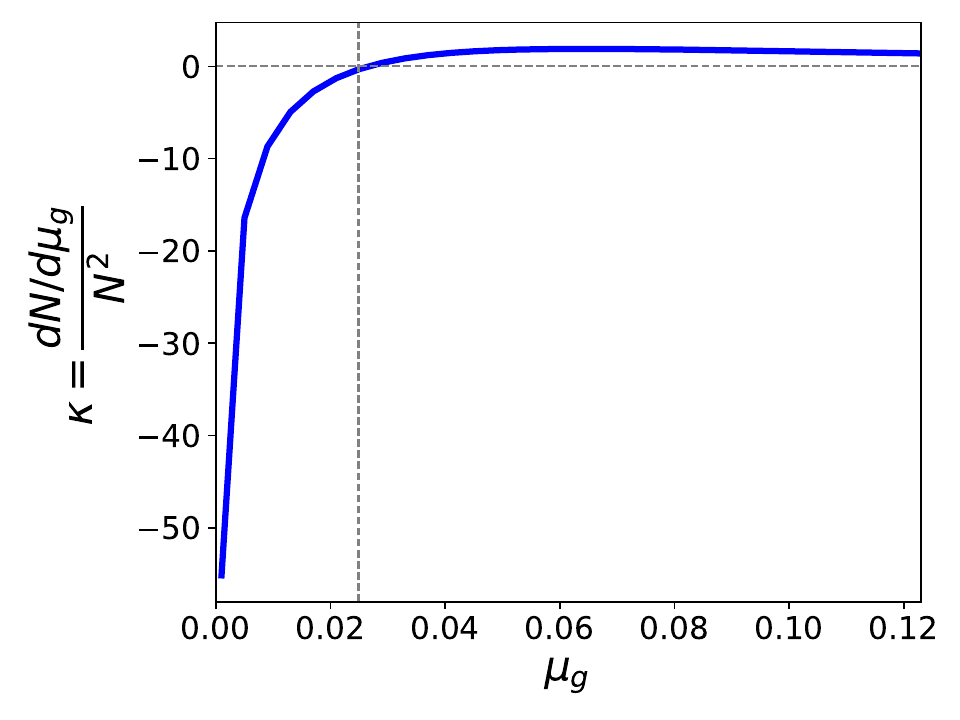}
    \caption{(Color online) The figure illustrates the variation of compressibility ($\kappa$) as a function of the chemical potential. The zero crossing of compressibility is noted at $\mu_g \approx 0.025$.}
    \label{fig:mu_vs_kappa}
\end{figure}

Compressibility describes the response of a system to changes in chemical potential or pressure. It supplies information on the  equation of state and the mechanical response of the fluid. For a homogeneous system, the isothermal compressibility is traditionally
expressed as \cite{Pethick_2008},
\begin{equation}
    \kappa_T = \frac{1}{n}\left(\frac{\partial n}{\partial P}\right)_T,
    \label{eq:thermo_kappa}
\end{equation}
where $n$ is the number density and $P$ is the pressure. Using $dP=n d\mu$ at fixed temperature. Hence, we can re-write the expression of isothermal compressibility at $T=0$ with $\mu_g$ as the scaled chemical which can be noted as, 
\begin{equation}
    \kappa = \frac{1}{n^2}\left(\frac{\partial n}{\partial\mu_g}\right).
    \label{eq:kappa_density}
\end{equation}
We can calculate the density from Eq.(\ref{eq:inital_ansatz}) to obtain the compressibility result which is depicted in Fig.~\ref{fig:mu_vs_kappa}.  Interestingly, we observe a zero crossing at $\mu_g\sim0.02$. The negative compressibility in general suggests that the condensate expands when squeezed or as the pressure increases, or its chemical potential drops as more particles are added.
In the droplets, states are characterized by clustering of atoms, and thus increase the number of particles and lower the chemical potential. As a natural effect, the compressibility is negative in the droplet domain and, intriguingly, we observe the zero crossing at $\mu=0.025$ which is in the vicinity of the equilibrium position mentioned earlier \cite{Debnath_2021}. The negative compressibility suggests that when we apply pressure, the system will expand and vise-versa. Strong particle interactions can cause the system's compressibility to turn negative. Rather than making the fluid rigid and incompressible, this triggers a collapse or instability, causing a uniform condensate to break apart into uneven, dense droplets or spatial patterns.
%In our numerical analysis of the finite system, we define the corresponding quantity as follows,
%\begin{equation}
%    \kappa(\mu_g)=\frac{1}{N^2}\frac{dN}{d\mu_g}.
%    \label{eq:kappa_number}
%\end{equation}
%So, derivative can be evaluated numerically using a central finite difference:
%\begin{equation}
%    \frac{dN}{d\mu_g}\simeq \frac{N(\mu_g+h)-N(\mu_g-h)}{2h},
%    \label{eq:finite_difference}
%\end{equation}
%where $h$ is a sufficiently small step size.

\begin{figure}
    \centering
    \includegraphics[width=0.8\linewidth]{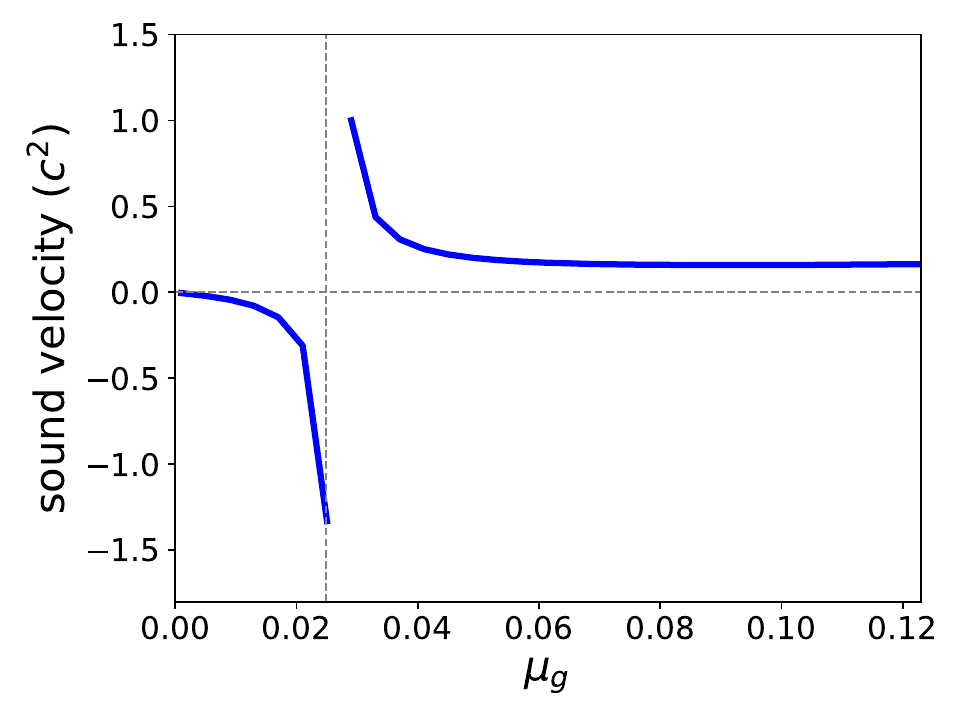}
    \caption{(Color Online) The square of sound velocity ($c^2$) as function of $\mu_g$ is depicted here. The discontinuity in $c^2$ is the result of change in the nature of compressibility of the fluid at $\mu_g\sim0.025$.}
    \label{fig:sound_vel}
\end{figure}

The propagation of sound in a superfluid is closely related to its thermodynamic behavior, precisely to the compressibility and superfluid fraction. Within this framework of superfluid hydrodynamics, the sound velocity at zero temperature is determined by the interplay between these two quantities. Following the hydrodynamic relation discussed by Geier et. al. \cite{geier2025superfluidity}, the first-sound velocity can be expressed as
\begin{eqnarray}
    mc^2=f_s(n\kappa)^{-1},
    \label{eq:sound_vel}
\end{eqnarray}
where $m$ denotes the mass of an individual particle (we have used $m=1$), $f_s=n_s/n$ is the superfluid fraction and $n$ and $n_s$ denote the total and superfluid densities, respectively. In the limiting case of a completely superfluid system, where $f_s=1$, the expression is reduced to the conventional hydrodynamic result for the sound velocity. In our calculation, we employ this relation to determine the first-sound velocity using the calculated superfluid fraction and compressibility of the system. 

We obtained a first hint of a transition while studying the condensate fraction, which becomes more pronounced when we examine the sound velocity. We observe a clear discontinuity of the square of sound velocity ($c^2$, as noted in Fig.~\ref{fig:sound_vel}). This discontinuity arises from the sign change in compressibility indicating the complex velocity of the sound mode. This is a clear signature of the second order phase transition \cite{sachdev2011quantum}. In this region, instead of oscillating as a wave, small density perturbations grow exponentially in time, driving the modulational instability. We have already commented on a similar outcome while studying the Bogoliubov theory in binary condensate \cite{singh2026josephson}. 

\section{Information measurement of quantum droplet }\label{FS}
We are now interested in tracing the droplet to soliton transition through information theoretic tools and whether it leaves any imprint. Further, we plan to investigate whether this transition has any important manifestation from the perspective of quantum sensing.

In the context of quantum sensing, the biggest roadblocks are environmental noise and measurement decoherence. As quantum droplets are self bound macro molecular structures held by internal quantum fluctuations and they retain their quantum coherence even in the presence of external white noise \cite{das2025one}.

Information theoretic measurements have been widely used to characterize quantum states in recent past \cite{khan2009ground, siddik2024information, das2025one}. Moreover, these calculations also suggest us more plausible avenues for application in quantum sensing. Here, we plan to summarize our findings for homogeneous Q1D quantum gas in the realm of BMF interaction through SE, FI, FS and WF calculations.

\subsection*{Shanon Entropy and Fisher Information}
The theoretical framework for quantifying information, introduced by Claude Shannon in 1948 and known as Shannon entropy, stands as the bedrock of information theory \cite{shannon1948mathematical}. This seminal formulation has since catalyzed the development of a variety of sophisticated methods for measuring information. Furthermore, Fisher information has emerged as another prominent information-theoretic measure, providing a complementary perspective on the information content encoded in a probability distribution. Although entropy-based measures primarily characterize the global spreading and uncertainty associated with a distribution, Fisher information is particularly sensitive to its local spatial variations and structural changes \cite{fisher1922mathematical}. The complementary nature of these two measures makes them especially useful for investigating changes in the underlying density profile of quantum systems. Therefore, in the present work, we focus on these two information measures. We study these quantities by varying the scaled chemical potential $\mu_g$.

%\subsection{Shannon entropy}
We have observed that as the system progresses towards the quantum droplet phase, the probability density distribution $\rho(x)$ undergoes a gradual transformation. To discern the shift in the global characteristics of this distribution, we initially employed the Shannon entropy as a tool for analysis. This classical measure enables us to capture the nuances of the distribution's evolution, providing a clear perspective on how the system's informational content is altered during this transitional phase. Shannon entropy in the position space is described as \cite{Layek_2023}:
\begin{equation}\label{Shannon_entropy}
	S_{\rho} = -\int \rho(x) \ln(\rho(x))dx
\end{equation}
Here, $\rho(x)$ represents the density distribution corresponding to wavefunction $\psi(x)$ which is normalized to $1$.
\begin{comment}
\begin{figure}
	\centering
	\includegraphics[width = 0.83\linewidth]{Shannon_Entropy.pdf}
	\caption{(color online) Here, we present the variation of the Shannon entropy ($S_{\rho}$) as a function of the chemical potential ($\mu$). The figure illustrates how the spatial information content of the system changes with increasing chemical potential. It can be clearly observed that the slope of ($S_{\rho}$) with respect to ($\mu$) decreases monotonically as the value of ($\mu$) increases.}
    \label{shannon_entropy_plot}
\end{figure}
\end{comment}
%In information theory, Shannon entropy measures the average level of uncertainty or randomness in a set of possible outcomes. 
%\subsection{Fisher information}

Next, we calculate the Fisher information which is particularly attuned to the local rearrangements within the density distribution, thereby serving as a measure of localized informational change. 
%To extract insights regarding the subtle variations in the probability distribution that accompany the formation of quantum droplets (QDs), we turn to Fisher information. Specifically, we examine Fisher information in both the coordinate representation and its associated forms. 
%This approach allows us to capture and analyze the intricate local dynamics and shifts in the density distribution during the QD formation process. 
It is represented as \cite{Edwards-2005}: 
\begin{equation}\label{fisher_information}
	F_{\rho} = \int \frac{1}{\rho(x)}{\Big[\frac{d \rho(x)}{d x}\Big]^{2} dx}
\end{equation}

\begin{figure}
    \centering
    \includegraphics[width=0.83\linewidth]{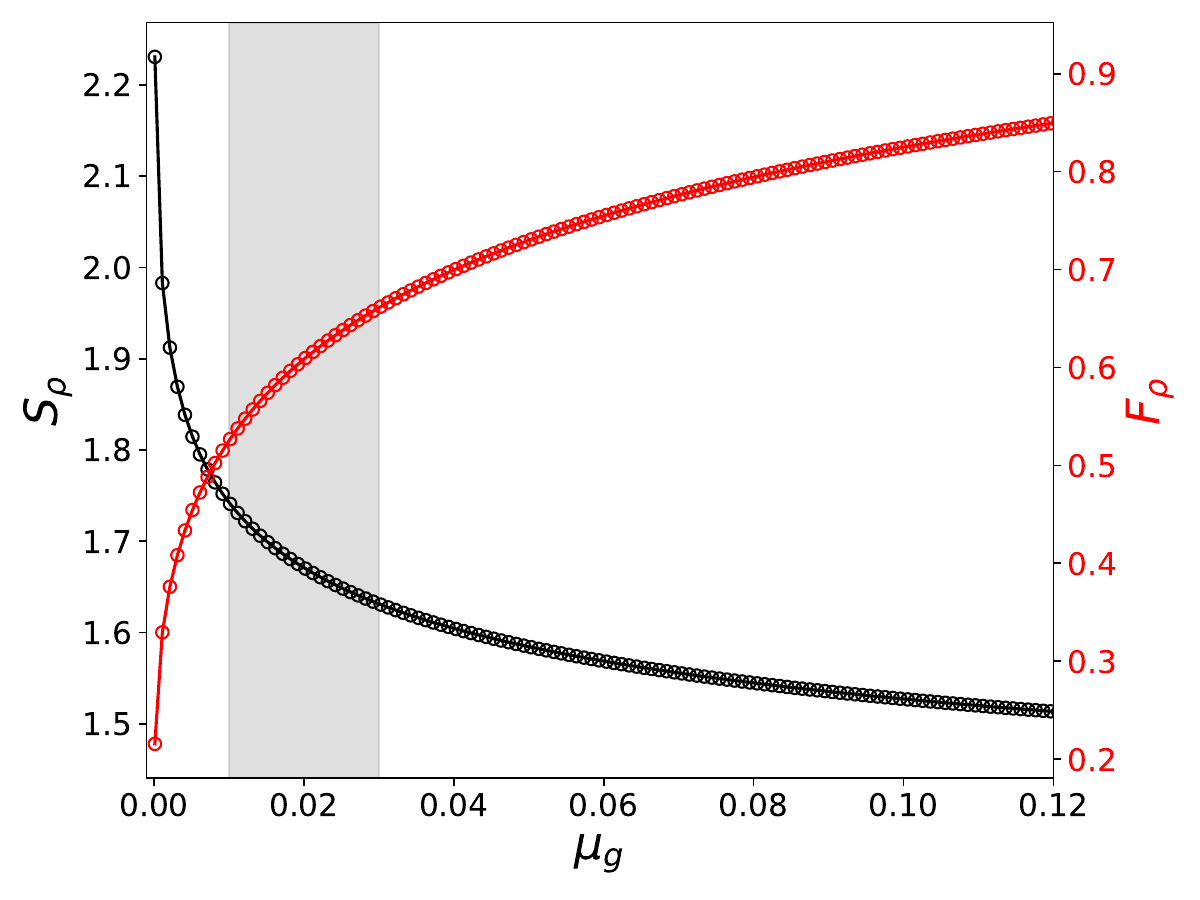}
    \caption{(Color Online) The FI and SE plotted together where left $y$-axis notes the variation of SE while the right $y$-axis describes FI. Furthermore, the shaded region in the figure represents the selected range of chemical potential, spanning from $\mu_g=0.01$ to $0.03$, within which we observe a sharp nonlinear bending of the observables.}
    \label{SF_FI}
\end{figure}
 %In our previous study of analytical model for droplet in Q1D we have noted that the equilibrium chemical potential for the analytical model is at about $\mu_0\sim-0.02$ or $\mu_g\sim0.02$ \cite{Debnath_2021}. 
We plot both of these quantities in a single frame in Fig.~\ref{SF_FI}. The left $y$-axis represents the SE, while the right $y$-axis denotes FI. For SE, we observe a progressive decrease in entropy as we change the chemical potential, which implies that as we move from flat-top droplet like state to a localized soliton-like state, the system becomes more ordered. However, the transition is not linear. In contrast, the variation of Fisher information has progressively grown as the chemical potential is increased or the system moves from a flat-top to a localized state. From the perspective of quantum sensing, a higher FI leads to higher precision in sensing. This result can also be interpreted in the context of Cram\'er-Rao (CR) bound which is inversely proportional to FI \cite{prakasa2020cramer}. A low CR bound suggests strong state sensitivity and narrow probability distributions which are more amenable for high precision quantum sensing. We also observe that the FI distribution in the figure is again nonlinear like the SE and attains a sharp bend at low chemical potential.

For a better visualization of the nonlinear bending, we introduce a shaded region in the figure where SE and FI have high bending. The region belongs to $\mu_g\in[0.01,0.03]$. We have already noted a signature of droplet to soliton transition around $\mu_g\sim0.02$. Hence, the shaded region appears to be of deep interest. Therefore, we plan to examine this region more closely. For that purpose, we employ another quantum informatic tool known as Fidelity susceptibility (FS). We have previously shown that FS is a good indicator for studying the transition from BCS cooper pairs to the Bose-Einstein condensate of composite bosons in a Fermi system \cite{khan2009ground}.

\subsection*{Fidelity Susceptibility}
The fidelity susceptibility (FS) is a generalized and powerful method for investigating quantum phase transitions and crossover phenomena. Characterizes the sensitivity of the ground-state wave function to a small variation in a controlling Hamiltonian parameter of the system. In particular, FS provides information on how rapidly the ground state changes as the system approaches a critical region. Therefore, a pronounced extrema or divergence in the fidelity susceptibility can serve as an indicator of a phase transition or crossover \cite{khan2009ground}. An important advantage of this approach is that it does not require prior knowledge of a local order parameter or a specific symmetry-breaking mechanism. Thus, fidelity susceptibility provides an intrinsic way to identify critical behavior and characterize the location and width of a transition or crossover directly from the evolution of the ground-state wave function. 

In particular, ground state fidelity $F(\mu + \delta \mu, \mu)$ supplies a scale of overlap between the ground state of a many body system corresponding to two slightly divergent values of a control parameter $\mu$ (if we consider $\mu$ as the controlling Hamiltonian parameter). The variation of $\mu$ (as $\delta \mu$) is removed by assuming the limiting expression for the fidelity of the ground state when $\delta \mu \rightarrow{0}$. Consider $|\psi(\mu)\rangle$ real and normalized (such that $\langle \psi(\mu) | \psi(\mu) \rangle = 1$) and, therefore, the fidelity for a small amount of $\mu$ can be noted as, 
\begin{eqnarray}
    F(\mu + \delta \mu, \mu) &=& \Big|\langle \psi(\mu + \delta \mu) \mid \psi(\mu) \rangle \Big| 
\end{eqnarray}
Using the Taylor expansion of $|\psi(\mu + \delta \mu ) \rangle$ around $\mu$ we can rewrite the wavefunction, as
\begin{eqnarray*}
    | \psi(\mu + \delta \mu ) \rangle = |\psi(\mu) \rangle + \delta \mu \frac{\partial |\psi(\mu) \rangle }{\partial \mu}  + \frac{(\delta \mu)^2}{2} \frac{\partial^2 |\psi(\mu) \rangle }{ \delta \mu^2} + \cdot\cdot\cdot ,
\end{eqnarray*}
Hence, the fidelity becomes,
\begin{eqnarray}
    &=& \Bigg[ \langle  \psi(\mu) | + \delta \mu \frac{\partial \langle  \psi(\mu) | }{\partial \mu}  + \frac{(\delta \mu)^2}{2} \frac{\partial^2 \langle  \psi(\mu) | }{ \delta \mu^2} + \cdot\cdot\cdot \Bigg] | \psi(\mu)\rangle.
    \nonumber\\
\end{eqnarray}
Following a systematic derivation, %and carefully carrying out the necessary calculations while taking into account the normalization condition,($\frac{\partial}{\partial \mu}\langle \psi(\mu) \mid \psi(\mu)\rangle=0$), we obtain the following expression. This condition ensures that the normalization of the wave function remains unchanged with respect to the variation of the chemical potential ($\mu$). By consistently applying this constraint throughout the derivation and simplifying the resulting terms, 
we finally arrive at the desired expression \cite{khan2009ground},
\begin{eqnarray}
    \ln F(\mu + \delta \mu, \mu)  = - \frac{(\delta \mu)^2}{4} \frac{\partial \langle \psi(\mu)}{\delta \mu} . \frac{\partial | \psi(\mu) \rangle}{ \partial \mu}
    \label{fidelity_en}
\end{eqnarray}

Consequently, fidelity susceptibility (FS) emerges when a sudden drop in ground state fidelity appears at the critical point,
\begin{eqnarray}
    \chi (\mu) = - \lim_{\delta \mu \to 0} \frac{4 \ln F(\mu + \delta \mu, \mu)}{(\delta \mu)^2}
    \label{fidelity_sucep_condn}
\end{eqnarray}
In the current scheme of discussion where we have used $\mu_g$ as the Hamiltonian parameter, the expression of FS from Eq.~\ref{fidelity_en} can be expressed as,
\begin{eqnarray}
    \chi (\mu_g) = \frac{\partial \langle \psi(\mu_g)}{\delta \mu_g} . \frac{\partial | \psi(\mu_g) \rangle}{ \partial \mu_g}
    \label{fidelity_sucep_condn}
\end{eqnarray}

\begin{figure}
    \centering
    \includegraphics[width=0.83\linewidth]{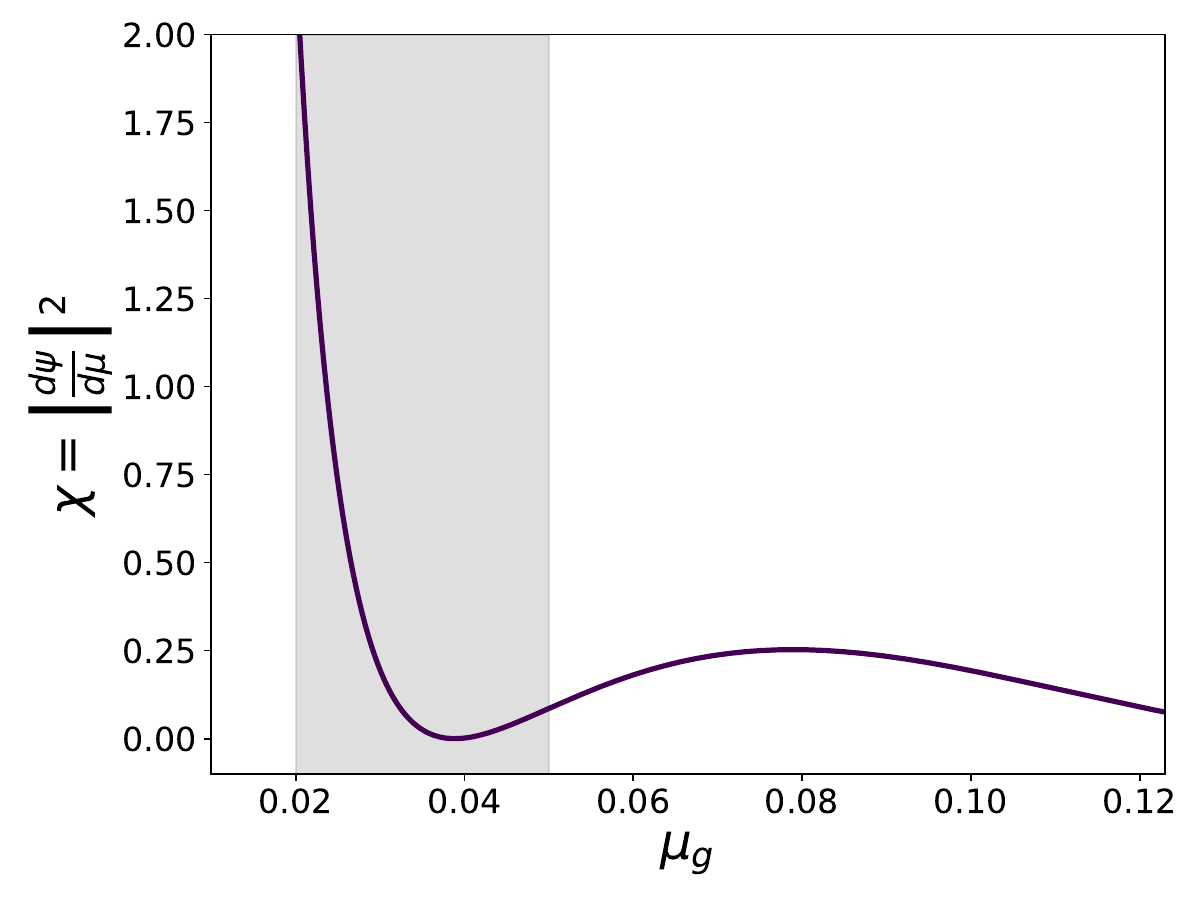}
    \caption{(Color Online) The figure depicts the fidelity susceptibility (FS), denoted by ($\chi$), as a function of $\mu_g$. The shaded region belongs to $\mu_g\in[0.02,0.05]$ where we notice sharp decline as well as a non-monotonic behavior of FS.}
    \label{Fidelity_mu_plot}
\end{figure}

The variation of $\chi$ with $\mu_g$ can be seen in Fig.~\ref{Fidelity_mu_plot}. We note distinct minima at $\mu_g=0.038$. When FS is high, it signifies that the overlap of the wavefunctions after a small change in the Hamiltonian parameter does not make a significant change, while low FS suggest a noteworthy change in the wavefunction due to small change in the Hamiltonian parameter. Here, very interestingly, we notice that the FS minima also lie very close to the equilibrium chemical potential ($\mu_g\sim0.038$). However, it is not exactly at the equilibrium point as discussed before. This might be due to the fact that we calculate the equilibrium density by neglecting the kinetic energy contribution; moreover, the finite atom number acts as an effective surface tension which shifts the transition threshold as FS captures the full spatial wavefunction. Also, it is important to note that FS is nearly zero at its minimum point, implying an overlap of two distinctly different quantum states. In Fig.~\ref{equi} we have tried to illustrate the situation schematically. 
As we tune $\mu_g$ consistently, the quantum states are changing and that change is reflected in the lowering of the FS. The mis-match becomes maximum at $\mu_g\sim0.038$ and after that we observe a gradual increase in the FS illustrating the closeness of similar quantum states reaching a maximum at $\mu_g\sim0.08$. Afterward, it again drops. From our discussion earlier, we realize that this is the region where droplets are mostly replaced by localized states and with higher $\mu_g$ even the condensate is changing toward a normal fluid (please see Fig.~\ref{fig:mu_vs_fraction}).

Until now our analysis has provided us the following information: (i) The entropy and FI calculation suggests solitonic state as a better tool to employ for quantum sensing as FI is relatively high and correspondingly low CR bound. (ii) It is possible to establish a clear demarcation between soliton and droplet state by systematic study of $f_c$, $f_s$, compressibility, sound velocity and FS. 

So the natural question comes why to ponder more upon the droplet from the perspective of quantum sensing? Here, we need to note that the droplets are more stable and can be available for much longer interrogation as compared to the localized structures whose lifetimes are considerably shorted by three-body losses. Also, droplets are more amenable for large numbers of atoms, while localized structures collapse or suffer severe density loss. 

Hence, it is now important to look at the phase-space dynamics to address the possible issue related to phase coherence. While the evolution of the density profile offers information about spatial deformation or location, these metrics
alone are insufficient to reveal deeper correlations between
position and momentum, which is essential to capture phase coherence and identifying non-classical excitation modes within the system. To address this, we employ the Wigner quasiprobability distribution function as a diagnostic tool to visualize
the phase-space dynamics of ultra-cold systems \cite{das2025one}.

\subsection*{Phase-Space Analysis}
A change in the real-space density distribution, such as the transition from a localized density profile to a flat-top density profile, can significantly modify the underlying phase-space structure of the quantum state. To investigate and visualize these changes simultaneously in position and momentum space, the Wigner function provides a useful and insightful representation. The Wigner function is a quasi-probability distribution in phase space that describes the quantum state in terms of the conjugate variables $x$ and $p$. Unlike conventional spatial density, which provides information only about the distribution of particles in real space, the Wigner function contains information about both the spatial and momentum characteristics of the quantum state. It can therefore reveal how the phase-space distribution evolves as the spatial density profile changes from a localized form to a flat-top configuration.

For a pure quantum state described by the wavefunction ($\psi(x)$), the Wigner function is defined as,
\begin{eqnarray}
    W(x, p ) = \frac{1}{\pi \hbar } \int_{-\infty}^{\infty} dy \text{ } \psi^*(x-y)\text{ }\psi(x+y) \text{ } exp{\Big( \frac{2 i p y}{\hbar}\Big)}.
    \label{Wigner_def}
    \nonumber\\
\end{eqnarray}
Here, $x$ represents the position coordinate, $p$ denotes the corresponding momentum, and $\hbar$ is the reduced Planck constant. The WF can provide valuable information about the localization, coherence, interference, and momentum distribution associated with the wavefunction. Consequently, by comparing the Wigner functions corresponding to localized and flat-top density profiles, one can gain a deeper understanding of how the modification of the real-space density influences the overall phase-space structure of the quantum state. 
\begin{comment}
    \begin{figure}
    \centering
    \includegraphics[width=0.93\linewidth]{density_wigner.pdf}
    \caption{(color online) Figure describe the two different density profile and corresponding phase-space plot. These phase-space generated by accounting the Eq.~\ref{Wigner_def}. The comparison between the two cases demonstrates how a change in the spatial density profile is reflected in the structure and distribution of the Wigner function. }
    \label{Wigner_plot_den}
\end{figure}
\end{comment}

\begin{figure*}
    \centering
    \includegraphics[width=0.3\linewidth]{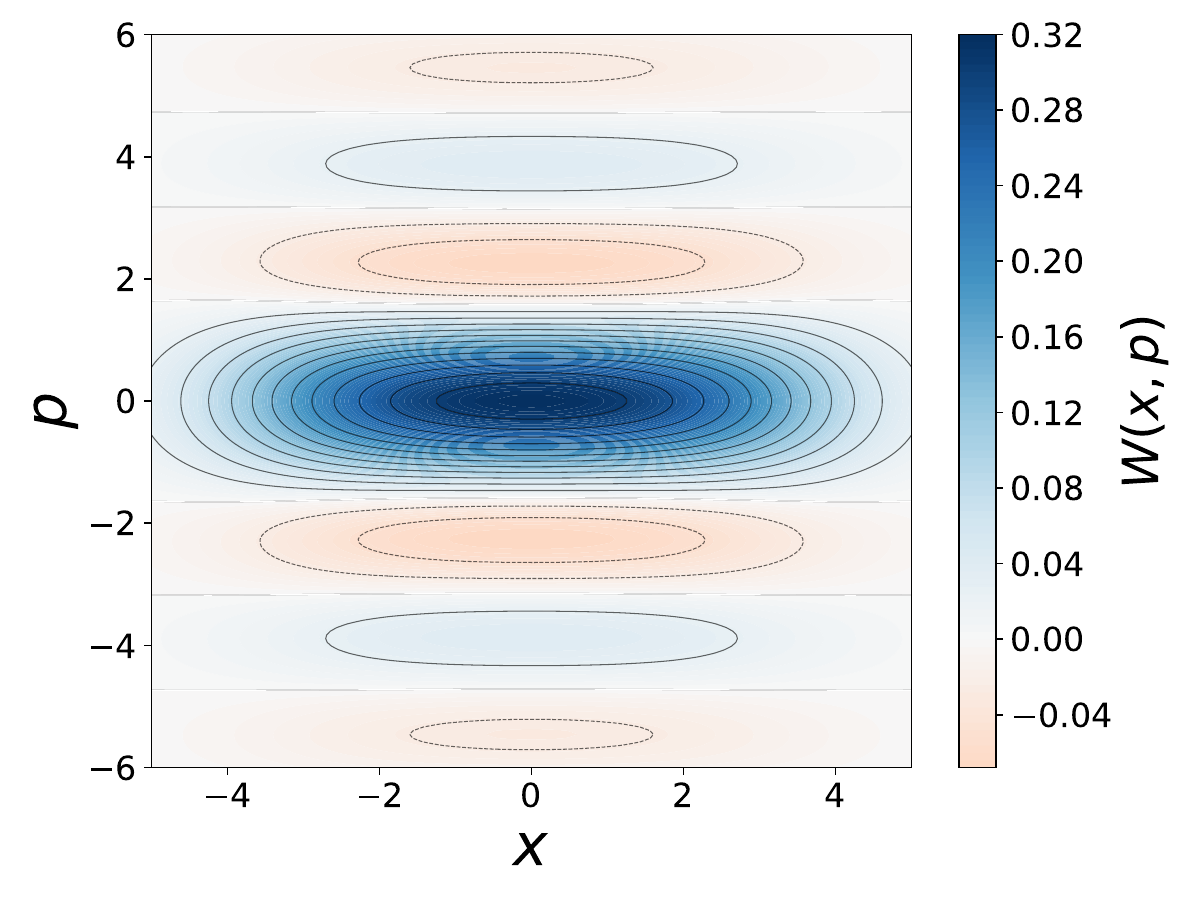}
    \includegraphics[width=0.3\linewidth]{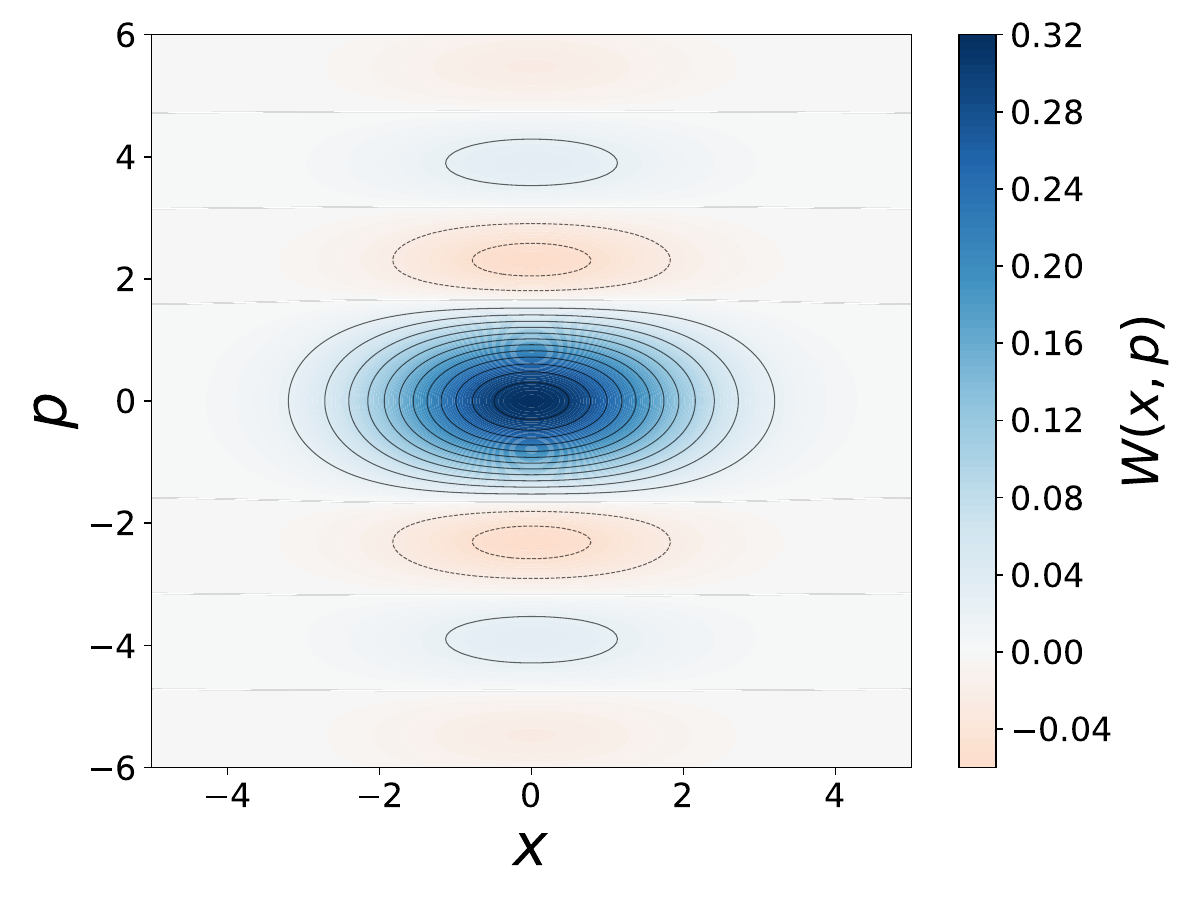}
    \includegraphics[width=0.3\linewidth]{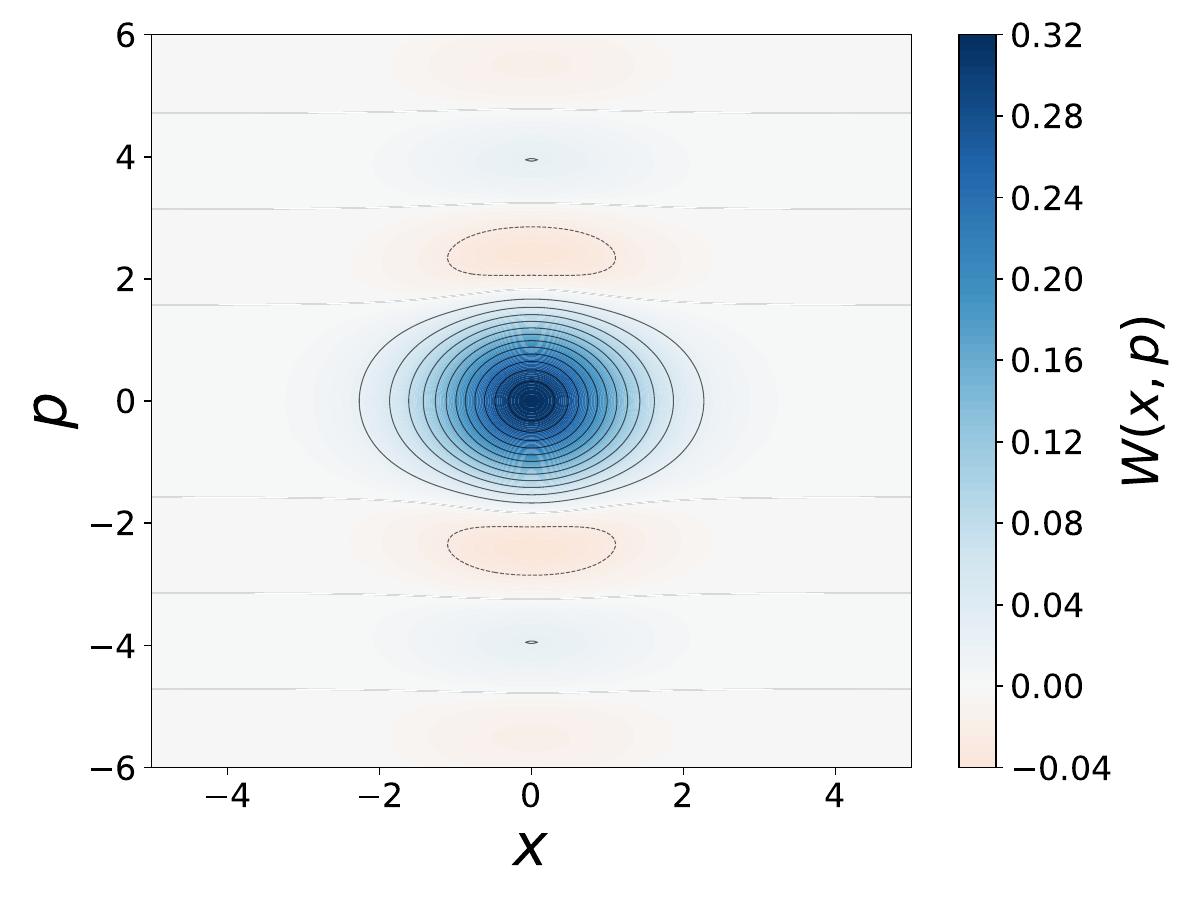}
    \caption{(Color Online) The Wigner function is illustrated here corresponding to three different density profiles with $\mu_g=0.0025, 0.025$ and $0.25$ respectively (from left to right). These phase-space generated by accounting the Eq.~\ref{Wigner_def}. The figures from left to right clearly illustrates the suppression of quantum interference.}
    \label{Wigner_plot_den}
\end{figure*}

In the preceding discussion, we have considered two distinct real-space density profiles: a localized density profile and a flat-top density profile. To investigate how these different density structures are reflected in phase space, we present the corresponding Wigner-function plots in Fig.~\ref{Wigner_plot_den}. In particular, the phase-space representation provides a more complete description of the underlying quantum state by simultaneously capturing its spatial and momentum-space characteristics. %It also reveals features of the quantum state that may not be apparent from the real-space density distribution alone.

The most striking feature in Fig~\ref{Wigner_plot_den} is the emergence of negative Wigner-function which is a signature of non-classicality and quantum interference in phase space. Negative regions often arise from interference fringes between distinct quantum components, such as in Schr\"odinger cat states or Fock states. As negative Wigner function boosts measurement precision by creating sub-Planck phase-space structures—tiny, rapidly oscillating interference fringes that make a quantum state hyper-sensitive to minuscule external shifts.

As illustrated in Fig.~\ref{Wigner_plot_den}, we have investigated the phase-space distribution of the system by calculating the Wigner function for different values of the parameter $\mu_g$. The corresponding results reveal a clear evolution of the phase-space structure as $\mu_g$ increases, which is closely associated with the transition in the spatial density profile from a flat-top to a localized configuration. For a relatively small value of $\mu_g=0.0025$, corresponding to the flat-top density regime, the Wigner function exhibits pronounced oscillatory structures accompanied by interference fringes, as shown in the extreme left panel of Fig.~\ref{Wigner_plot_den}. These oscillations and interference patterns provide valuable information about the quantum coherence and phase-space correlations present in the system.  As we increase the parameter to $\mu_g=0.025$ (the critical point noted above), the interference fringes become progressively less pronounced, and the oscillatory structures in the Wigner distribution begin to shrink. This behavior indicates a gradual modification of the phase-space distribution, with the interference features becoming less prominent as the system evolves away from the flat-top regime. The reduction in the extent and visibility of these oscillations suggests a change in the underlying coherence and spatial localization properties of the quantum state. Upon further increasing $\mu_g$ to $0.25$ (extreme right), the Wigner function develops a pronounced positive peak around the center of phase space, indicating that the dominant contribution to the distribution is concentrated near the central position and low-momentum region. In this regime, the previously observed interference fringes and oscillatory structures become significantly suppressed. Interestingly, the corresponding spatial density distribution also exhibits a strongly localized profile for the same value of $\mu_g$. This establishes a clear correspondence between the localization observed in the real-space density and the concentration of the Wigner distribution around the origin of phase space.

\begin{comment}
    As shown in Fig.~\ref{Wigner_plot_den}, the upper panel corresponds to the localized density profile, which is obtained for a comparatively larger value of $\mu$, together with its associated phase-space distribution. In this case, the Wigner function exhibits a phase-space structure corresponding to the localized nature of the density profile. In contrast, the lower panel represents the flat-top density profile, obtained for a comparatively smaller value of $\mu$, along with its corresponding Wigner-function distribution. The comparison between the two panels demonstrates that the transition from a localized to a flat-top density profile is accompanied by a noticeable modification of the underlying phase-space structure. Thus, the Wigner-function representation provides a useful means of characterizing the changes in the quantum state associated with different real-space density profiles.
\end{comment}

\section{Conclusion}\label{conclusion}
In this article, we examine the dropleton-soliton transition and its possible implications in quantum sensing. For this purpose, we first examine physical parameters such as condensate fraction, superfluid fraction, compressibility, and sound velocity as a function of the scaled chemical potential ($\mu_g$). This reveals a zero crossing in compressibility leading to complex sound velocity in the droplet region with clear demarcation at the critical chemical potential (calculated at critical density). The discontinuity shown in the square of sound velocity suggests a second order phase transition for homogeneous Q1D quantum gas while transiting from droplet state to localized state.

Next we extend our investigation to some of the common information theoretic tools like Shannon entropy and Fisher information. The results show a nonlinear variation SE and FI while we tune $\mu_g$ and move from flat-top to localized structure. We mark the region of the sharp change corresponding to $\mu_g\in[0.02,0.05]$.  Later, we move on to calculate the fidelity-susceptibility of the analytic solution while treating $\mu_g$ as the Hamiltonian parameter. We observe distinct minima of FS at $\mu_g\sim0.038$ which implies that in this region there is a maximum mismatch between the droplet and the localized states, leading to near orthogonality between the two states. 

From the perspective of quantum sensors, high FI yielding localized solutions appear more suitable. However, we also know that the droplets are more stable and scalable to high number of particles. Hence, we turned our attention to calculating the Wigner function in regions dominated by droplets, at the boundary, and solitons. We observe a distinct interference pattern and a negative Wigner function for QD and gradually the interference fades as we tune $\mu_g$. Negative regions correspond to oscillations on scales smaller than the Planck constant.
The tiny, rapidly oscillating interference fringes that make a quantum state hyper-sensitive to minuscule external shifts.

Hence, the current study shows two facets in the choice of quantum state for the purpose of quantum sensing, while the FI calculation is supportive towards localized state for choice. The Wigner function indicates the droplet state. Therefore, we consider this study to be of great interest to the quantum technology community for further analysis.

%\section*{Declaration} 
\section*{Acknowledgement}
AK thanks Anusandhan National Research Foundation (ANRF), Department of Science and Technology (DST), India for the support provided through the project number CRG/2023/001220. 
\begin{comment}
\subsection*{Availability of Data and Material}
Data and Material will be made available on request.
\subsection*{Competing Interests}
There is no competing interests involved for any of the authors.
\subsection*{Authors Contributions}
to be written
\end{comment}

\newpage
\bibliography{./my_ref_1}

\end{document}